\RequirePackage[T1]{fontenc}
\documentclass[conference]{IEEEtran}
\IEEEoverridecommandlockouts
\usepackage{cite}
\usepackage{amsmath,amssymb}
\usepackage{graphicx}
\newcommand{\varbase}[1]{\mathord{\mathpalette\scaledvarbase{#1}}}
\newcommand{\scaledvarbase}[2]{\scalebox{1.3}{\mathsurround=0pt$#1#2$}}
\usepackage{xcolor}
\usepackage{colortbl}
\usepackage{balance}
\usepackage{stfloats}
\usepackage{booktabs,tabularx}
\newcolumntype{Y}{>{\raggedright\arraybackslash}X}
\newcommand{\cmark}{\ensuremath{\checkmark}}
\newcommand{\xmark}{{\scriptsize$\times$}}
\usepackage{tikz}
\usetikzlibrary{arrows.meta,positioning}
\usepackage[hidelinks]{hyperref}
\title{UNAGI: An Operational Framework for Measuring Developer Performance in Agentic Coding}
\author{\IEEEauthorblockN{Alexandra Savelieva\IEEEauthorrefmark{1},
Dimitra Emmanouilidou\IEEEauthorrefmark{1},
Billy Dickson\IEEEauthorrefmark{1}\IEEEauthorrefmark{2}\thanks{Billy Dickson conducted this research as an Applied Scientist Intern at Microsoft, where he is an incoming Applied Scientist.},
Ivan Tashev\IEEEauthorrefmark{1}}
\IEEEauthorblockA{\IEEEauthorrefmark{1}Microsoft, Redmond, WA, USA\quad
\IEEEauthorrefmark{2}Indiana University, Bloomington, IN, USA\\
alexandra.savelieva@microsoft.com
}
}

\begin{document}
\maketitle

\begin{abstract}
Evaluating agentic software engineering requires measuring how engineers specify goals, coordinate agents, and verify results, not just the code an agent generates.
Functional progress, perceived effort, and tracking concurrent work describe different aspects of performance.
We present UNAGI, an operational framework for studying developer performance in agentic coding across explicitly specified work contexts.
The framework combines a formal measurement methodology with a configurable experimentation tooling.
The methodology defines the unit of observation, context variables, executable progress criteria, and comparisons between self-assessed and observed performance.
The tooling provides task bundles, concurrent agent workspaces, sequential test-verified milestones, event logging, and questionnaires for self-assessment.
We demonstrate UNAGI in a 24-participant experiment comparing developers' perceived sustainable workload with their task performance across different numbers of parallel coding sessions.
Most participants scored highest with more simultaneous sessions than they believed they could sustain without quality loss.
Self-reported limits varied widely, from one to more than ten sessions.
Sustainable workload limits and short-term task output gains should therefore be evaluated separately.
The contributions are UNAGI's measurement methodology and experimentation tooling, plus an empirical demonstration that motivates operational lessons and a research agenda for context-sensitive benchmarking and human oversight.
\end{abstract}


\section{Introduction}

An agentic coding system must be engineered as more than an autonomous code generator.
Engineers decide which goals to delegate, what tools and autonomy to provide, and how to coordinate concurrent work.
The effectiveness of these choices depends on both agent execution and the developer's ability to direct and evaluate it.
As with other automation, delegating execution does not remove human work; it shifts that work toward oversight, which can become harder with the increase of automated output for review \cite{bainbridge1983ironies,simkute2024ironies}. Recent workplace evidence links heavier AI oversight to greater mental fatigue and information overload \cite{bedard2026brainfry}.
The validation problem then narrows down to assessing the developer--agent workflow \emph{under specified operating conditions}, not just the capability of the agent's model.

Repository benchmarks establish whether agents can resolve issues under executable tests \cite{jimenez2024swebench}, and agent--computer interface research shows that interaction design affects autonomous performance \cite{yang2024sweagent}.
These are important inputs, but they do not establish how a developer performs when supervising several sessions or changing the information supplied to an agent.
Developer-productivity research likewise distinguishes performance from activity and experience \cite{forsgren2021space}, including differences between perceived and automatically measured productivity \cite{meyer2014productivity,beller2021gap}.

Evidence from AI-assisted programming makes these distinctions consequential.
Developers use code-generating tools for both acceleration and exploration \cite{barke2023grounded}, and tool preference need not imply better task completion \cite{vaithilingam2022expectation}.
Bounded tasks and field experiments with developers have shown benefits from assistance \cite{peng2023copilot,cui2026fieldexperiments}, whereas experienced maintainers in a randomized study took longer despite believing that assistance accelerated them \cite{becker2025metr}.
Engineering decisions therefore require measurements whose objectives, task context, and human involvement are explicit.

\begin{table*}[!b]
\centering
\caption{Selected studies of developers working with AI coding tools. $N$ is the number of participants. Concurrent sessions are independently progressing AI sessions a participant manages at once; in this study, the count is fixed per block. \\ \cmark{} = reported; \xmark{} = not reported. Entries for this study refer to evidence reported in this paper.}
\label{tab:study-designs}
\footnotesize
\setlength{\tabcolsep}{3.8pt}
\renewcommand{\arraystretch}{1.15}
\begin{tabularx}{\textwidth}{@{}l r >{\hsize=1.2\hsize}Y >{\hsize=.8\hsize}Y l c c c c@{}}
\toprule
 & & & & & \multicolumn{4}{c}{Included modalities} \\
\cmidrule(l){6-9}
Study & $N$ & AI tool & Participant activity & Concurrent & Interaction & Task & Self- & Physio- \\
 & & & & sessions & telemetry & outcome & report & logy \\
\midrule
Barke et al.~\cite{barke2023grounded} & 20 & Copilot completion & Programming tasks & 1 & \cmark & \xmark & \cmark & \xmark \\
Brandebusemeyer et al.~\cite{brandebusemeyer2026experience} & 22 & Copilot compl./chat & Work tasks (field) & 1 & \cmark  & \cmark & \cmark & \xmark\\
Chen et al.~\cite{chen2026workflows} & 20 & Copilot vs.\ OpenHands & Coding tasks & 1 & \cmark & \cmark & \cmark & \xmark \\
Wu et al.~\cite{wu2026delegation} & 203 & Agents & Online survey only & n/a & \xmark & \xmark & \cmark & \xmark \\
Long et al.~\cite{long2026parallelpilot} & 16 & GitHub Copilot CLI/Chat & Parallel coding tickets & Self-chosen & \cmark & \cmark & \cmark & \xmark \\
\midrule
\textbf{This study} & \textbf{24} & \textbf{GitHub Copilot CLI (Agency)} & \textbf{Parallel staged coding} & \textbf{1, 3, 4, 5, 10} & \cmark & \cmark & \cmark & \xmark \\
\bottomrule
\end{tabularx}

\vspace{2pt} 
\end{table*}

We present \emph{UNAGI} (\emph{User Navigation, Agent Guidance, and Instrumentation}), an operational framework for measuring developer performance in \emph{agentic coding}, where developers delegate tasks to coding agents and supervise their work.
The framework combines a formal measurement methodology with a configurable experimentation tooling.
``Operational'' means translating measurement objectives into study procedures, executable scoring, and auditable evidence.
In our study, developers direct agents through natural language, while code inspection and editing remain possible.
The methodology links executable progress criteria, time-stamped event tracking, and repeated performance self-assessment signals by developers through a common measurement specification.
``Formal'' means explicit observation units, scoring functions, aggregation rules, and evidence requirements.

Table~\ref{tab:study-designs} positions the application among selected studies of AI-assisted programming and agent supervision. 
Our contributions are a formal methodology (Secs.~\ref{sec:measurement}--\ref{sec:procedure}), implemented in a configurable experimentation tooling (Sec.~\ref{sec:tools}), and a 24-participant study with engineering lessons (Secs.~\ref{sec:application}--\ref{sec:results}).
The application is a controlled experiment designed to answer a research question: how many parallel sessions each developer feels they can handle, and how that compares with the load at which they scored highest.
The experiment shows why perceived sustainable workload and short-term task output require separate evaluation, informing a research agenda for benchmarking, observability, and human oversight (Sec.~\ref{sec:transfer}).

\section{A Formal Measurement Specification}
\label{sec:measurement}

\subsection{Define Context Before Measuring Performance}

We describe an experimental context as
\begin{equation}
 \varbase{c}=(\mathcal{T}, A, I, V, H, \varbase{n}),
\end{equation}
where $\mathcal{T}$ specifies the task set and repository state; $A$ the agent, model, tools, and autonomy policy; $I$ the interface and information available to the developer and agent; $V$ the verification and reward policy; $H$ the time budget and stopping rule; and $\varbase{n}$ the number of available, parallel sessions.
The lowercase index $b$ identifies a block, not the budget specification $H$.
Participant experience and familiarity are recorded separately as background variables, not folded into a claimed context-independent ability score.
The context specification identifies which components are manipulated, held constant, or allowed to vary naturally.
This goal-to-question-to-measurement logic follows the Goal Question Metric approach \cite{basili1994gqm}; our specialization is the explicit human--agent information boundary and alignment of concurrent task history with signals of self-assessment.

\begin{figure*}[t]
\centering
\includegraphics[width=1.00\textwidth]{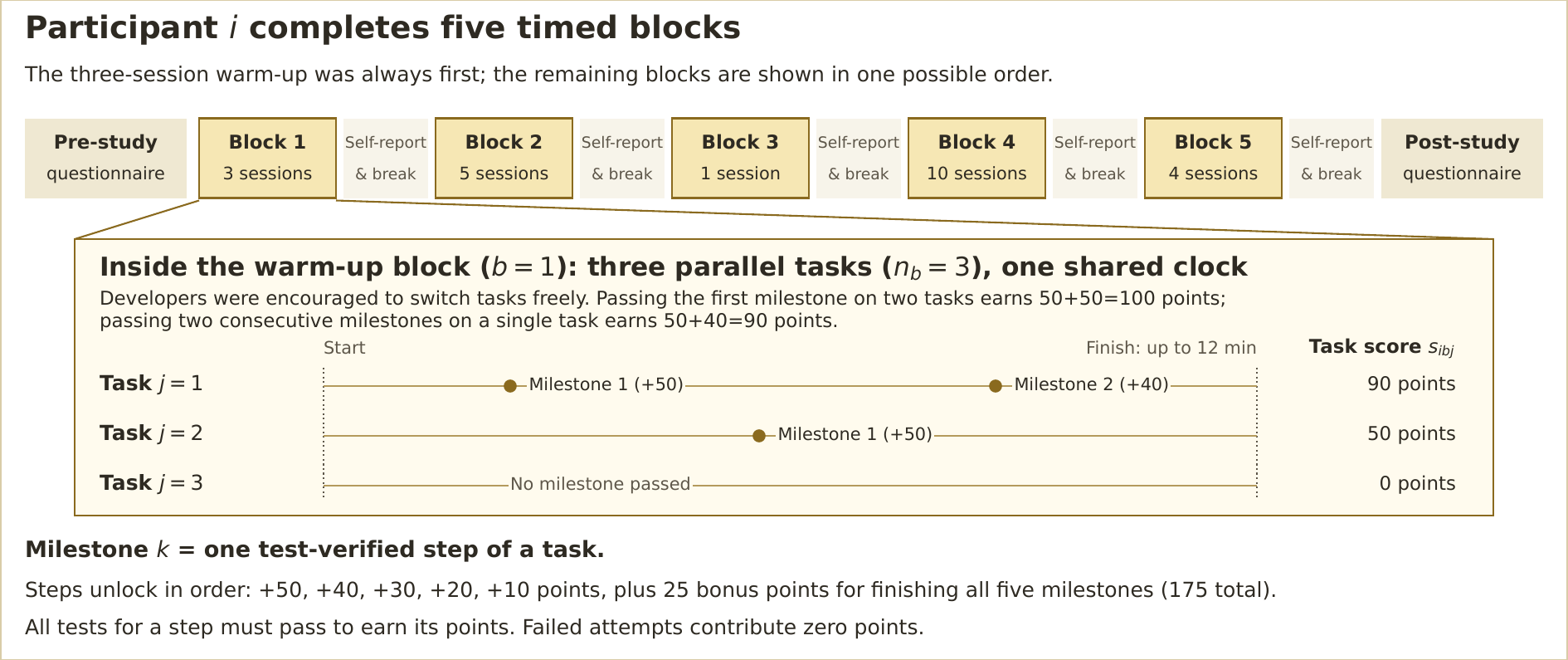}
\caption{Study timeline and an illustrative three-task block. Each task offers five sequential milestones. Dots mark milestones earned during the 12-minute block. {Two of three tasks earned points ($C_{ib}=2/3$). Together they earned 140 points ($P_{ib}=140$), or 70 points per productive task ($D_{ib}=70$).}}
\label{fig:study-timeline}
\end{figure*}

The unit of observation is a \emph{participant--block}, not an agent message, test case, or generated line of code.
A \emph{condition} specifies an experimental setting; a \emph{block} is a timed work period under that setting.
Task-level records are nested within blocks, and blocks within participants (Fig.~\ref{fig:study-timeline}).
Thus, 24 people completing five blocks provide 120 participant--block observations, not 120 independent participants.
For concurrent work, $\varbase{n}$ denotes sessions made available; it does not imply that every agent continuously executes or that the developer attends to all sessions equally.

Before data collection, the measurement specification should state a primary objective and its unit, a stopping boundary, secondary outcomes, exclusions, missing-data rules, and planned comparisons.
For example, ``maximize test-verified progress within 12 minutes'' is operationally different from ``maximize number of completed tasks'' or ``work without a perceived decline in quality.''
We retain these distinctions throughout the application.

\subsection{Define Observable Progress Independently of Opinion}
In this section, read the subscripts from left to right: participant $i$, block $b$, task $j$, milestone $k$. A \emph{milestone} is a step in a task; UNAGI awards points to the participant's score only when the program passes all acceptance tests for that step.
$\varbase{e}_{ibjk}$ is 1 if the milestone was earned by block finish and 0 otherwise. In Fig.~\ref{fig:study-timeline}, the second dot on Task~1 means $\varbase{e}_{ib12}=1$: the participant earned that task's second milestone, adding 40 points.
For comparisons across participants, block identifiers are aligned by task bundle and session count, not presentation order.
A task earns the rewards for its passed milestones, plus a bonus only if all milestones pass.
Within a block, task $j$ has $K_j$ milestones, with reward $\varbase{w}_{jk}$ for milestone $k$ and completion bonus $\beta_j$.
Participant $i$'s score for task $j$ in block $b$ is
\begin{equation}
 \varbase{s}_{ibj}=\sum_{k=1}^{K_j}\varbase{w}_{jk}{\varbase{e}_{ibjk}}
       +\beta_j\prod_{k=1}^{K_j}{\varbase{e}_{ibjk}}.
 \label{eq:taskscore}
\end{equation}
Milestones are credited by executable acceptance criteria, not by an agent claiming success or a participant rating their performance.
In a sequential task, the next milestone becomes available only after the current one is passed.
Already credited milestones are not counted again on repeated test runs.
The specification must distinguish \emph{accrued progress} from a fresh assessment of the final code: a later regression does not automatically erase an earlier award unless the scoring policy explicitly requires that behavior.
With one task per session, $\varbase{n}_b$ counts both available tasks and sessions in block $b$.
Define block output $P_{ib}$, the number of productive tasks $\varbase{m}_{ib}$, coverage $C_{ib}$, and productive-task depth $D_{ib}$ as
\begin{align}
 P_{ib}&=\sum_{j=1}^{\varbase{n}_b}\varbase{s}_{ibj}, &
 \varbase{m}_{ib}&=\sum_{j=1}^{\varbase{n}_b}\mathbf{1}[\varbase{s}_{ibj}>0],\\
 C_{ib}&=\varbase{m}_{ib}/\varbase{n}_b, &
 D_{ib}&=P_{ib}/\varbase{m}_{ib}\quad(\varbase{m}_{ib}>0).
 \label{eq:decomposition}
\end{align}
The indicator $\mathbf{1}[\cdot]$ is 1 when the bracketed statement is true and 0 otherwise.
Depth is undefined, not zero, when no task earns points.
Define pooled depth $D_b^{\mathrm{pool}}=\sum_iP_{ib}/\sum_i\varbase{m}_{ib}$, summing over the $N$ participants with a matching block $b$ and requiring a positive denominator.
This is a ratio of totals, not an unweighted mean of participant-level depths.
The bars in $\overline{P}_b$ and $\overline{C}_b$ denote arithmetic means across those same participants.
Consequently, $\overline{P}_b=\varbase{n}_b\overline{C}_bD_b^{\mathrm{pool}}$ when their task counts $\varbase{n}_b$ are equal.
This identity is useful both interpretively and as an integrity check: output can increase through wider coverage, deeper progress, or simply more available opportunities.

We additionally retain unweighted milestone counts and fully completed-task counts.
These make sensitivity to the reward schedule visible.
Dividing by the maximum available score answers a different question from total output: a larger task pool enlarges the denominator.
Similarly, dividing every score by the nominal budget does not estimate an individual's actual working speed when early completion is possible.
The primary application therefore reports points within a common time allowance, not a causal productivity gain per minute.

\subsection{Keep Experience and Functional Outcomes Distinct}

Subjective measurement captures aspects of work that a task evaluator cannot.
Immediately after each block, participants use UNAGI's questionnaire for self-assessment, answering the questions on a 1--10 scale; selected items appear in Table~\ref{tab:self-report-items}.
BLK01--BLK06 adapt the six NASA Task Load Index (NASA-TLX) dimensions \cite{hart1988tlx}; the response format, positively directed success item, and absence of pairwise weighting differ from the original instrument.
External provenance for BLK07--BLK09 is not documented in the available instrument records; they are additional single-item measures, not presented as validated scales.

The demand composite is the arithmetic mean of BLK01, BLK03, BLK05, BLK06, and BLK07: mental demand, time pressure, effort, frustration, and invested mental effort.
It is study-specific, not a standard NASA-TLX score.
Control (BLK08) and lost-track (BLK09) are analyzed separately rather than incorporated into an undifferentiated workload score.
Higher control and perceived success are favorable; higher demand and lost-track are unfavorable.
The distinction matters because a flat demand curve need not imply stable tracking.
Lost-track relies on self-assessment signal from the developer; it is not an objective attention measurement or a full operationalization of situation awareness \cite{endsley1995awareness}.

Complementary physiological approaches study programming-task difficulty \cite{fritz2014difficulty}, map sensor measurements to source code \cite{stolp2024cognitide}, and examine developer experience using wearables \cite{brandebusemeyer2025wearables}.
Such measurements are outside the results reported here.

For the comparison between self-assessed and observed performance, let $L_i$ be participant $i$'s reported sustainable session limit and $\mathcal{N}$ the set of tested session counts.
With one block per tested count, define $P_i(\varbase{n})=P_{ib}$ for the block $b$ with $\varbase{n}_b=\varbase{n}$.
Then
\begin{equation}
 \mathcal{M}_i=\operatorname*{arg\,max}_{\varbase{n}\in\mathcal{N}}P_i(\varbase{n})
 \label{eq:maximum}
\end{equation}
is the set of tested session counts attaining the highest observed block score, with ties retained.
Each score retains its block's task bundle and other context settings; this is not a comparison holding all other context variables constant.
Because block $b$ offers up to $175\,\varbase{n}_b$ points, a maximum based on total points tends toward larger session counts; we therefore also report the count that maximizes points per available task, $P_{ib}/\varbase{n}_b$.
Agreement means $L_i\in\mathcal{M}_i$.
Responses outside the tested grid, interval-censored responses such as ``More than 10,'' and ``Not sure'' are kept distinct.
The comparison tests coincidence between two operational definitions; it does not establish whether either is a person's true optimum.

\section{A Reusable Study Procedure}
\label{sec:procedure}

\subsection{Tasks and Rewards}

Task sets should specify starter code, dependencies, input/output requirements, acceptance tests, milestone sequence, reward values, the information visible to each party, and the intended task familiarity and production relevance.
A causal concurrency experiment should rotate interchangeable task bundles across loads and participants, with balanced order after a separate practice exercise \cite{wohlin2012experimentation}; a pilot should check solvability, completion times, floor and ceiling effects, and whether the time budget permits multiple human--agent iterations.
An identical reward schedule does not establish equivalent task difficulty.
The task oracle must be tested independently of the coding agent: visible cases support debugging and hidden cases discourage solving only demonstrated examples, but neither specifies software quality.

\subsection{Developer Self-Assessment}

Before the first block, record relevant programming experience, language familiarity, AI-tool use, prior parallel-session habits, and an initial prediction of sustainable concurrency.
The prediction must precede exposure to experimental outcomes if it is to represent an expectation rather than retrospective reconstruction.
Task-level tracking should keep abandoned, untouched, partially completed, and fully completed tasks distinguishable.
Collect ratings after every block, before the next one, naming the just-completed block as the reference period.
After all blocks, repeat the sustainable-limit question, ask where overload was first experienced, and obtain explanations of task-selection and supervision strategies.
Questions about a preferred operating point should name the objective: sustained quality, maximum output, comfort, and confidence are not synonyms.

\subsection{Analysis}

The framework defines the execution and data collection approach, but metrics are defined based on the research question(s) that the experimental studies are designed to address and may include various aggregations of data points across participants or within subjects.

\section{The Experimentation Tooling}
\label{sec:tools}

\subsection{Architecture}

The UNAGI tooling implements the measurement specification and study procedure with a native Rust/egui desktop interface, a local Python/FastAPI service, and SQLite persistence.
The experiment configuration declares task bundles, concurrency, block duration, model identifier, block-order policy, and when self-assessment questions are served; a separate questionnaire bank holds stable item identifiers, prompts, and response options, so a study can change its manipulation without silently changing its measurements.

\subsection{Human Mediation}

For the study task sets, the participant sees the current step's requirements, while the agent workspace omits that step's detailed specification and tests; the participant must communicate requirements and relay relevant feedback.
This intentional manipulation of human involvement limits ecological validity for workflows where agents read issue descriptions and repository tests directly.
Participants can paste into the agent terminal, but task-description prose is non-selectable and the copy control provides only fenced input/output-format examples.
Visible test inputs and expected outputs can be inspected; hidden-test inputs, expected and observed outputs, and implementations are not shown to participants, and test feedback is not forwarded to the agent automatically.
These restrictions define the information boundary being studied.
Because the tooling also offers an editor, we do not claim that every interaction was a prompt or that all code was agent-authored.

\subsection{Scoring and Logging}

The evaluator runs the task entry point in a local Python subprocess for each test, feeds standard input, and compares normalized output with the expected result, distinguishing accepted output, wrong answers, runtime errors, and timeouts.
It is not a security sandbox; untrusted repositories or dependencies require an isolated execution environment.
The study's five sequential milestones award 50, 40, 30, 20, and 10 points, plus a 25-point bonus for completing all five (175 per task); these are configured progress rewards, not calibrated units of difficulty, value, or code quality.

SQLite stores block-run identifiers, realized block order, task slots, milestone states, scores, submission snapshots, verdicts, visible/hidden pass counts, execution durations, timestamped interface events, and self-assessments, so an analyst can check \emph{why} and \emph{when} a score was credited.
The analysis joins scoring exports and questionnaire responses through controlled pseudonymous identifiers and validates uniqueness, participant--block coverage, task counts, sequential milestone tracking results, score bounds, and equality of boundary-aligned task totals with archived block scores.
Only aggregate figure data accompany this draft; input fingerprints and a regeneration script identify the source snapshot behind each result.

\section{Practical Application: Reported Limits vs. Measured Performance}
\label{sec:application}

We applied UNAGI to a question developers face when running several coding agents at once:
\emph{How many parallel sessions does a developer feel they can handle, and how does that compare with the load at which they scored highest?}

\subsection{Study Design and Procedures}


In total, 24 technology participants were recruited - pilot participants from earlier iterations were excluded and not part of the 24. Ten participants reported 16$+$ years of programming experience.
On a scale of 1-10, participants reported overall programming experience with a median $\mathrm{med}=8/10$, $\mu=7.14/10$, $\sigma = 2.15$ and self-reported ability to track multiple tasks scored a median $\mathrm{med}=6/10$, $\mu=5.61/10$, $\sigma = 2.69$.
Here $\mathrm{med}$, $\mu$, and $\sigma$ denote the median, mean, and standard deviation of the reported ratings, respectively.
The 24 participants completed five nominally 12-minute blocks with 1, 3, 4, 5, and 10 concurrent sessions.
Each encountered 23 task instances, yielding 120 participant--blocks and 552 participant--tasks.
The three-session block was always first and served as warm-up.
The remaining four blocks were shuffled in order per participant; the archive confirms varied realized orders rather than a common sequence.

Tasks were bounded Python programs involving games, text processing, data transformation, and small simulations.
For example, participants progressively extended a game or an input-driven utility rather than implementing a complete production feature in an unfamiliar large repository.
Every participant received the same task bundle at a given load, but different loads used different bundles.
Accordingly, the observed score curves describe the tested combinations of concurrency and task content, not an identified causal effect of adding sessions.
The methodology exposes this confound rather than making it disappear through normalization.

%
The study received IRB, safety and privacy approval by the Microsoft Research Ethics Committee.
The in-person appointments lasted approximately two hours, including on-boarding, questionnaire, and break time. The hands-on coding time from the five blocks amounted to 60 minutes of work total.
Participants used a Windows workstation with one display.
Each session ran GitHub Copilot CLI through \texttt{agency copilot}, an internal command-line wrapper, requesting the model identifier \texttt{claude-opus-4.8}; the identifier is a configuration record, not a guarantee of fixed service behavior, so replications should archive the effective command and resolved model.
Participants' running scores remained visible during each block as additional motivation.


\begin{table}[!ht]
\centering
\begin{minipage}{\columnwidth}
\caption{Self-reporting measures and questions.}
\label{tab:self-report-items}
\footnotesize
\setlength{\tabcolsep}{2pt}
\setlength{\arrayrulewidth}{.25pt}
\arrayrulecolor{black!22}
\renewcommand{\arraystretch}{1.18}
\begin{tabularx}{\linewidth}{|>{\raggedright\arraybackslash}p{.18\linewidth}|>{\raggedright\arraybackslash}p{1.45cm}|Y|}
\hline
\textbf{Measure} & \textbf{When asked} & {\footnotesize\textbf{Question}}\\\hline
{Predicted limit} & {Pre-study (PRE00)} & \fontsize{7.5}{9}\selectfont {``Before starting, what is the largest number of simultaneous AI coding sessions you think you could sustain without the quality of your work starting to suffer?''}\\\hline
Mental demand & Post-block & ``How mentally demanding was this block?''\\\hline
Time pressure & Post-block & ``How rushed or time-pressured did you feel?''\\\hline
Effort & Post-block & ``How hard did you have to work?''\\\hline
Frustration & Post-block & ``How frustrated did you feel?''\\\hline
Mental effort & Post-block & ``How much mental effort did you invest?''\\\hline
Demand & Post-block & Mean of the five ratings above.\\\hline
Perceived success & Post-block & ``How successful were you at this block?''\\\hline
Control & Post-block & ``How in control of the sessions did you feel?''\\\hline
Lost track & Post-block & ``How often did you lose track of a session?''\\\hline
Overload onset & Post-study (POST01) & \fontsize{7.5}{9}\selectfont ``Thinking back, what is the fewest simultaneous sessions at which you started to feel overloaded?''\\\hline
Sustainable limit & Post-study (POST02) & \fontsize{7.5}{9}\selectfont What is the largest number of simultaneous AI coding sessions you think you could sustain before the quality of your work suffers? \\\hline
\end{tabularx}
\par\smallskip\raggedright\fontsize{7.5}{9}\selectfont
\textit{Response options:} All post-block questions: 1--10 rating or ``Prefer not to answer.'' Overload onset: 1, 3, 4, 5, or 10 sessions, or ``I never felt overloaded.'' Predicted and sustainable limit: 1--10 or ``more than 10'' sessions. Questions allowed ``Not sure'' or no response.
\end{minipage}
\end{table}

Table~\ref{tab:self-report-items} lists the pre-study question, eight block questions, and the two post-study questions. All 120 participant--blocks had the ratings required for the analysis. The overload question (POST01) asked for the fewest sessions at which participants recalled feeling overloaded; the sustainable-limit question (POST02) asked how many sessions they believed they could sustain without losing quality. Neither asked them to predict which block would earn them the most points.
Neither question asks for an ideal session count.
Numeric POST02 responses supply the reported sustainable limits $L_i$ used in the score comparison.
The background and concurrency-limit items are contextual study questions; the available question bank records no established-scale attribution for them.
Nineteen participants gave an exact numeric POST02 response, one selected ``More than 10,'' and four selected ``Not sure.''
We did not encode uncertainty as zero or turn the open-ended category into an artificial value of eleven.

\section{Results of the Application}
\label{sec:results}

\begin{figure*}[t]
\centering
\includegraphics[width=0.9\textwidth]{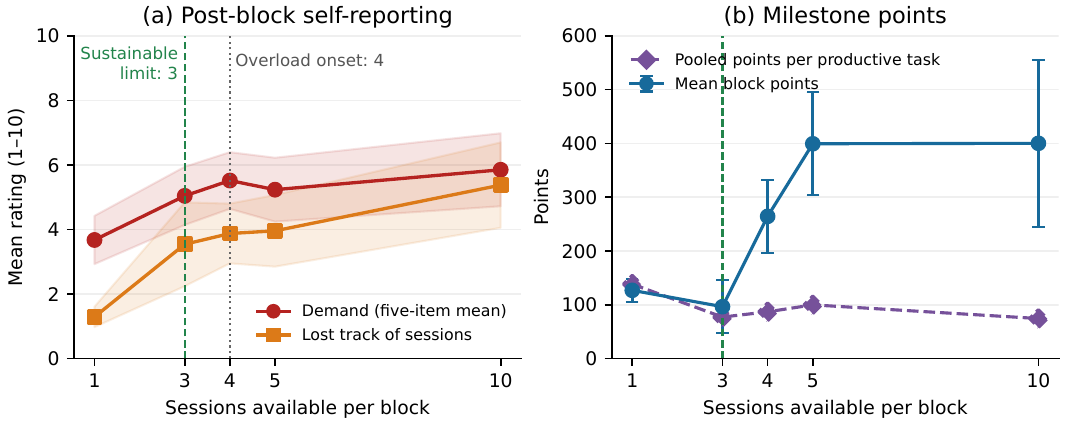}
\caption{Self-reporting and milestone points by sessions available per block for $N=24$. (a) Mean post-block ratings for demand (five-item mean) and the item on losing track of sessions. Shading shows 95\% confidence intervals. Vertical lines mark the median reported sustainable limit (3 sessions; 19 numeric responses) and median recalled overload onset (4 sessions; 16 numeric responses), not safety thresholds. (b) Mean block points and pooled points per productive task. Error bars show 95\% confidence intervals for mean block points only. The three-session block was always the warm-up, and each session count used a different task set. Lines connect tested conditions only.}
\label{fig:trajectories}
\end{figure*}

\subsection{The Subjective Plateau Does Not Locate  Score Maximum}

Figure~\ref{fig:trajectories}a places subjective demand and lost-track alongside the reported sustainable limit, without interpreting that limit as a safety threshold.
The mean demand score rose from 3.67 at one session to 5.04 at three, then varied between 5.23 and 5.85 over the higher tested loads.
The paired one-to-three increase was 1.37 points (95\% CI $[0.64,2.10]$).
Meanwhile, lost-track rose from 1.29 at one to 5.38 at ten, and control fell from 6.50 to 4.46.
These trajectories motivate measuring experience as more than one composite.
They do not themselves measure objective task performance or certify a numerical overload threshold.
Self-reported limits differed widely between participants. Numeric sustainable limits ranged from one to ten sessions (one: 3 participants; two: 4; three: 5; four: 4; six, eight, and ten: 1 each); one participant answered more than ten and four were unsure. Recalled overload onset ranged from one to ten sessions (one: 1; three: 2; four: 9; five: 3; ten: 1); six participants never felt overloaded and two were unsure.
The median exact numeric sustainable limit was three sessions, and the median recalled overload onset was four among 16 numeric responses.
The demand plateau, reported limit, and recalled onset are therefore different summaries with different denominators.
None should be labeled the objectively best number of agents.
This variation is consistent with workload research, which treats the ``red line'' at which demand exceeds capacity as dependent on the person, task, and context rather than as a fixed constant \cite{grier2008redline}. Multiple-resource theory predicts more interference when concurrent tasks compete for the same perceptual, cognitive, or response resources \cite{wickens2008multiple}; parallel coding sessions largely compete for the same reading, reasoning, and typing resources, which may explain why lost-track kept rising after demand leveled off. The median overload onset of four sessions also echoes estimates that people can hold about four chunks in working memory \cite{cowan2001magical}. We do not claim this link: sessions are not memory items, onset was recalled after the study, and participants could only name a tested count (1, 3, 4, 5, or 10).

\subsection{Similar Totals Hide Different Coverage and Depth}

Figure~\ref{fig:trajectories}b and Table~\ref{tab:blocks} present objective outcomes from passed milestones and completed tasks.
Mean block scores were 126.9, 96.5, 264.4, 399.4, and 400.2 at loads 1, 3, 4, 5, and 10.
The low three-session score is inseparable from warm-up and task content.
Five and ten had similar observed means, but the paired difference of 0.8 points had a wide 95\% interval, $[-117.5,119.1]$ ($t(23)=0.015$, $p=.988$).
This is not evidence of equivalence.
Thirteen participants scored lower at ten than at five, nine scored higher, and two tied.

\begin{table}[t]
\caption{Performance by session count.}
\label{tab:blocks}
\centering
\footnotesize
\setlength{\tabcolsep}{3pt}
\renewcommand{\arraystretch}{1.08}
\begin{tabular}{@{}rrccrr@{}}
\hline
\shortstack{Count of\\ sessions} & \shortstack{Max.\\scores} & Scores & Coverage (\%) & \shortstack{Pooled\\depth} & \shortstack{Completed\\tasks} \\
\hline
1 & 175 & 126.9 (51.1) & 91.7 (28.2) & 138.4 & 0.29 (0.46) \\
3 & 525 & 96.5 (117.5) & 41.7 (37.1) & 77.2 & 0.13 (0.61) \\
4 & 700 & 264.4 (160.1) & 76.0 (31.7) & 86.9 & 0.21 (0.83) \\
5 & 875 & 399.4 (226.5) & 80.0 (30.6) & 99.8 & 0.96 (1.46) \\
10 & 1,750 & 400.2 (367.7) & 53.8 (31.7) & 74.5 & 0.46 (2.04) \\
\hline
\end{tabular}
\par\smallskip
\begin{minipage}{\columnwidth}
\footnotesize
\textit{Note.} Scores, coverage, and completed tasks are mean (SD) across 24 participants. Depth is total points/total productive tasks.
\end{minipage}
\end{table}

At ten, more available tasks maintained aggregate output even though coverage was lower than at five and productive tasks progressed less deeply.
Pooled productive-task depth fell from 99.8 to 74.5 points, approximately 25\%.
One session had the deepest productive tasks, while five had the highest mean fully completed-task count (0.96 versus 0.46 at ten).
The mean number of milestones earned, without reward weighting, was also higher at five than ten (10.08 versus 9.17 per block).
Thus, the near-equal point totals do not imply equal patterns of accomplishment, and the result is not solely an artifact of reporting weighted scores without their components.

\subsection{Reported Limits and Score-Maximizing Counts Differ}

\begin{figure}[t]
\centering
\includegraphics[width=\columnwidth]{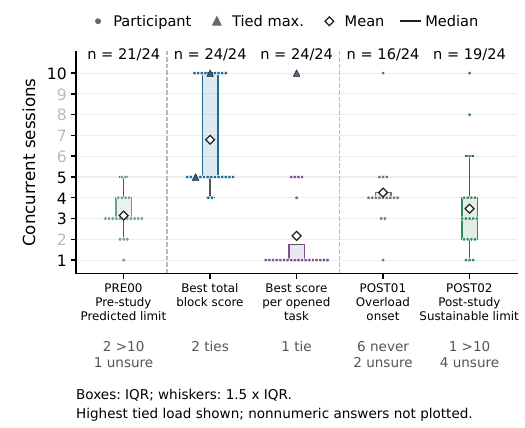}
\caption{Session-count distributions for two score objectives and two self-reports. Points represent participants; triangles mark tied maxima displayed at the highest tied count. Diamonds show means and horizontal lines medians. Boxes span the interquartile range (IQR); whiskers reach the most extreme observations within 1.5 IQR of the quartiles. Only exact numeric questionnaire answers are plotted; omitted categories are counted below each group.}
\label{fig:session-distributions}
\end{figure}

Figure~\ref{fig:session-distributions} compares participants' maximizing counts for total block points $P_{ib}$ and points per available task $P_{ib}/\varbase{n}_b$ with their POST01 and POST02 responses.
The per-available-task measure includes zero-credit tasks and differs from productive-task depth $D_{ib}$; it measures average credited progress, not independent code quality.
The median displayed maximizing count is five for total points but one for points per available task.
Both score distributions include all 24 participants; exact-response medians are four for overload onset (16 respondents) and three for perceived sustainability (19 respondents).
The per-available-task point at ten represents a tie across all tested counts, not a unique peak.
These are descriptive comparisons of different objectives and partly different respondent subsets, not a paired significance test.

Using the higher tested load to display tied score maxima, 13 participants scored highest at five sessions, nine at ten, and two at four.
Comparisons pair each participant's POST02 answer with their own score-maximizing counts, rather than comparing only a group median with a group mean.
Of 19 participants who reported a numeric sustainable limit, 16 earned their highest block total at a higher session count. This direction is partly built into the design: maximum points rise from 175 at one session to 1,750 at ten, and the three-session block was always the warm-up. No participant's total peaked at one or three sessions, where 12 of the 19 reported limits lie. Under points per available task, the median maximizing count is one, below the median reported limit of three.
Six of these reports named untested counts (two, six, or eight), making exact matching impossible by design.
Importantly, non-coincidence persisted for all 13 respondents whose reported count was on the tested grid, although the same bias toward larger blocks applies to them.
The two tied maxima occurred among participants answering ``Not sure'' and therefore do not drive the numeric-response result.

\emph{Answer to the RQ:} developers' felt limits were individual, ranging from one to more than ten sustainable sessions, with six participants never feeling overloaded. Each participant's reported sustainable count and their observed score-maximizing count did not coincide in this sample; 16 of 19 numeric respondents scored highest in total points at a higher load, a direction that larger blocks favor by design. Which load looks best therefore depends on the objective.
However, this does not establish that participants were wrong about sustainability.
POST02 asks about avoiding a quality decline over sustained work; the objective measure rewards functionally verified progress during short blocks.
Participants can rationally prefer fewer sessions than maximize immediate points.
Conversely, a comfortable condition can still yield limited output.
The methodological result is that the ``best'' session count depends on the objective: perceived sustainable quality, total points, and points per available task each point to different counts.

\emph{Limitation of the study  design}
Shuffling the blocks after the warm-up does not rule out order or fatigue effects, especially because block orders were not evenly balanced across participants. Short, game-like tasks and visible scores may encourage different strategies from real project work.  

\section{Engineering Lessons and Open Research Agenda}
\label{sec:transfer}

A replication can use the UNAGI tooling or another implementation that preserves the measurement specification and required evidence.
Future studies can vary task context, coordination policy, session duration, and agent configuration; only the bounded-task study is demonstrated here.
Three open problems follow.

\paragraph{Validation objectives and benchmark design}
How should a benchmark evaluate the joint developer--agent system rather than isolated agent output?
Coverage and depth distinguish breadth from completion for independent tasks, but interdependent changes can pass local tests and fail when integrated.
Replications need versioned requirements, dependency structure, integration-level oracles, and independently assessed change quality.
Rotate task bundles and orders while documenting autonomy, latency, and effective model configuration.
This connects requirements research (what success means), testing (oracle adequacy), and architecture (coordination constraints).
Comparability comes from explicit constructs and within-context contrasts, not treating arcade points as universal quality units.

\paragraph{Observability and coordination}
Which observations help distinguish task progress from a developer's ability to track concurrent work?
Studies of developer activity switches \cite{meyer2017worklife}, cross-project multitasking \cite{vasilescu2016multitasking}, and task-dependent interruption effects \cite{ma2024interruptions} motivate recording attention allocation alongside output.
Capacity modeling in multi-vehicle supervisory control \cite{cummings2008capacity} and multi-agent oversight interfaces such as OrchVis \cite{zhou2025orchvis} provide complementary settings for studying coordination.
In one ten-session block, a task's second milestone (+40) was accepted after the recorded block end: the task record showed 90 points, but the analysis credits 50 because it counts only milestones accepted before the block-finish event.
This late-credit case motivates recording submission, result, and participant-visible feedback times with task/run identities and declaring attribution rules before analysis.
Session summaries, persistent state displays, and notification policies may reduce resumption costs \cite{parnin2011resumption,parnin2010cues,monsell2003switching}.
Vary one policy while holding tasks and scoring fixed; measure verified progress, tracking, and control separately.

\paragraph{Calibration and shared evidence}
Can developers predict which session count will give them the highest score within a fixed time? Future studies could compare these predictions with results from repeated trials. A separate open question is whether reported sustainable limits predict work quality over longer periods. Testing this will require longer sessions and clear quality checks. How well do these findings transfer across tasks, tools, and organizations? Shared task and test versions, logging formats, questionnaires, and analysis code would help researchers answer this question.  

\balance
\section{Conclusion}

We contribute UNAGI, an operational framework for evaluating the \emph{joint developer--agent system}, not just agent capability.
The framework integrates a formally specified measurement methodology with a configurable experimentation tooling, supporting repeatable experiments that combine independently scored task accomplishment with separately measured developer experience under explicitly specified work contexts.
This provides a foundation for evaluating orchestration and interface designs, opening future research questions around context-sensitive benchmarks, observability, and human oversight.
In the first application of Unagi as part of a 24-participant experiment, self-assessment signals limits of sustainable concurrency varied widely between developers, did not match with score-maximizing session counts, and different objective measures favored different loads, suggesting many potential directions for future research.


\section*{Acknowledgments}
We thank Mark Russinovich and Cormac Herley for their invaluable contributions to the research design;
Avery Anderson, Jenna Butler, Emerson Murphy-Hill, and Nadia Nahar for their valuable feedback;
and David Speirs and Josh Pollock for their organizational support.

\bibliographystyle{IEEEtran}
\bibliography{references}
\end{document}